\documentclass[conference]{IEEEtran}
\usepackage[T1]{fontenc}
\usepackage[utf8]{inputenc}
\usepackage{cite,graphicx,booktabs,tabularx,xcolor,microtype,textcomp,amsmath,amssymb,alltt}
\usepackage[hidelinks]{hyperref}
\newcommand{\doi}[1]{doi:\,\href{https://doi.org/#1}{\nolinkurl{#1}}}
\makeatletter\@beginparpenalty=10000\makeatother
\newcolumntype{L}{>{\raggedright\arraybackslash}X}
\newcolumntype{R}{>{\raggedleft\arraybackslash}X}
\IEEEoverridecommandlockouts

\begin{document}
\title{Executable Payroll Rules: Empirical Evaluation of a Multi-Layer Verification Pipeline for Canadian Statutory Updates}
\author{\IEEEauthorblockN{Allan MacGregor}\IEEEauthorblockA{\textit{Independent Researcher}\\ \href{mailto:allan@allanmacgregor.com}{allan@allanmacgregor.com}\\ ORCID: \href{https://orcid.org/0009-0004-3679-1630}{0009-0004-3679-1630}}}
\maketitle
\thispagestyle{plain}
\begin{abstract}
Every year, payroll providers in Canada need to bring their systems in line with new deduction formulas from the Canada Revenue Agency and Revenu Québec. The agencies publish the formulas as documents rather than code, we found no official machine-readable test suite, and the agencies' own calculators do not always follow the published documents. We present a multi-layer verification pipeline in which each new edition is entered as data and checked automatically, built around \texttt{lean-\allowbreak{}payroll-\allowbreak{}ca}, an executable specification of the published formulas in Lean 4. A script compares every amount with each place the published document prints it, Lean proofs check that the published constants follow from the rates and thresholds, and the build compares the calculated deductions with recorded results of the two official calculators. To evaluate the pipeline, we put maintenance errors into the specification one at a time and recorded which checks stopped them. The pipeline stopped every wrong amount. In a partially independent replay, an AI agent entered the January 2027 edition again from the documents, and every amount matched. The amounts in a new edition can therefore be verified by a deterministic, checkable process. We also measure how far the same checks extend to changed rules and formulas, use the specification to catch errors in a separate payroll library, and document where the official calculators depart from their published formulas. The specification, its test vectors, and example libraries in two languages are public.
\end{abstract}

\section{Introduction}\label{sec:1}

A payroll system in Canada withholds income tax, Canada Pension Plan (CPP) or Quebec Pension Plan (QPP) contributions, Employment Insurance (EI) premiums, and, in Quebec, parental insurance (QPIP) premiums from every pay. \textbf{The amounts follow formulas that two agencies publish.} The Canada Revenue Agency (CRA) publishes T4127, \emph{Payroll Deductions Formulas}, with a new edition for 1 January of each year and often another for 1 July \cite{r1}. Revenu Québec publishes TP-1015.F-V, \emph{Formulas to Calculate Source Deductions and Contributions} \cite{r2}. Each edition changes rates, thresholds, maximums, and constants for the federal government and for 13 provinces and territories, and sometimes changes a rule.

Whoever maintains a payroll calculation system has to enter each new edition within about four to six weeks. CRA's list of payroll updates gives 19 November 2026 for the January 2027 edition, 19 November 2025 for the January 2026 edition (after an earlier version in May), and 5 December 2024 for the full January 2025 edition \cite{r3}. Each applies to the first pay of January, and the 2027 guide notes that some of its amounts apply only if enacted as proposed.

The agencies publish the formulas as prose and tables, not as code. We found worked examples in their guides, but no official machine-readable test suite for either agency's formulas and no certification of payroll calculations by either agency, which matches our experience in the industry. \textbf{How to test a payroll calculation is left to whoever implements it.} CRA certifies software for filing returns, and Revenu Québec certifies software for filing slips and returns.

The closest thing to an official test is each agency's online calculator. T4127 says that CRA's calculator can be used to verify deductions ``in most commonly occurring situations''. But the calculators do not always follow the published formulas. For an Ontario employee paid \$67.30 a week who receives a \$10,000 bonus in January 2027, the formula in T4127 gives a CPP contribution of \$575.00, whereas CRA's calculator gives \$0.00. A provider that tests only against the calculator would accept the second figure.

This paper comes from our experience running the engineering organization at a Canadian HR and payroll provider. Every year, once the agencies had published, a subject matter expert and a software engineer would read the new edition and the changes to the formulas, update our internal systems, and write the necessary tests, all in a crunch before the first day of January. With nothing official to test against except CRA's online calculator, the process was prone to human error. When we implemented the formulas according to the documentation and the calculator gave a different answer, we had to reach out to CRA for clarification.

Our goal is something close to continuous integration for payroll deductions, where each new edition is entered as data and an automated build checks it. That works for the amounts, which are most of what changes in an edition, while a changed rule or formula still needs a person to read it and encode it.

\textbf{Claim.} Canada's payroll deduction rules can be written as an executable Lean 4 specification, and the amounts in each new edition can then be verified by a deterministic, checkable process that tests them against the published documents, machine-checked proofs, and recorded calculator results.

In the January 2027 edition, 129 amounts changed, while the six editions since January 2024 brought six rule changes in total. The same checks also stop most of the wrong rules and formulas we tried, but not all of them. The document comparison and the build rejected 20 of 26 rule switches. The other six showed up only when CI compared the regenerated test vectors with the committed ones, and a new edition has no committed vectors to compare with. Of 60 changed formulas, 41 were rejected and 19 got through.

\textbf{Contributions.}

\begin{enumerate}
\item
  \emph{The procedure} (Section~\ref{sec:3}) uses a Lean 4 reference, \texttt{lean-\allowbreak{}payroll-\allowbreak{}ca}, in which a new edition is entered as data and then checked against the published documents, with proofs that tie the published constants to the rates and thresholds.
\item
  \emph{An evaluation of what the checks catch and what they miss} (Sections~\ref{sec:5} and~\ref{sec:6}): seeded year-end errors, one replayed edition update, the same errors seeded in a downstream library, and a comparison with testing against the official calculators alone.
\item
  \emph{A record of where the two official calculators depart from the published formulas} (Section~\ref{sec:4}), with 20 named departures that, added to the published formulas, reproduce 3,961 of 3,984 answered calculator results, and 23 results of CRA's calculator that remain unexplained.
\end{enumerate}

Earlier work has already written law as executable specifications: Catala \cite{r4} did it for parts of US and French law, and Mlang \cite{r5} for the French income tax. We add the yearly update as the object of study and a measurement of which errors each check stops.

\section{Background}\label{sec:2}

\textbf{What is published.} T4127 gives each deduction as a formula over named factors. Income tax for a pay period, for example, starts from annual taxable income \texttt{A}, applies a rate \texttt{R} and a constant \texttt{K} from a table of brackets, subtracts credits, and divides by the number of pay periods \texttt{P}. The tables of Chapter 8 print the rates, thresholds, and constants for each jurisdiction. TP-1015.F-V does the same for Quebec income tax, QPP, and QPIP. A January edition prints every amount, and a July edition prints what changed.

\textbf{What changes each year.} Most of an edition consists of amounts: bracket thresholds, the constants \texttt{K}, basic personal amounts, and CPP and EI rates and maximums. For the January 2027 edition, 129 amounts differ from the July 2026 edition. Some editions also change a rule: a new bracket, a different way to reduce the basic personal amount, a new credit floor. We found six rule changes across the six editions from January 2024 to January 2027.

\textbf{Published constants.} The constant \texttt{K} for a bracket makes \texttt{R \ensuremath{\times} A \ensuremath{-} K} equal the tax computed bracket by bracket. It follows from the rates and thresholds, and CRA prints it rounded to the dollar, so an edition's tables can be checked against themselves: a \texttt{K} that is not the exact constant rounded to the dollar is a transcription error, in the document or in the copy. The published maximum contributions likewise follow from the ceilings and rates.

\textbf{The calculators.} CRA's Payroll Deductions Online Calculator (PDOC) and Revenu Québec's WebRAS compute the deductions for one pay entered in a web form. They are the only official executable form of the rules. T4127 points to PDOC as a way to verify deductions in common situations; neither calculator comes with test cases, and PDOC does not compute Quebec income tax.

\textbf{Units and names.} The reference keeps money in cents as integers and names its fields after the symbols of T4127 (\texttt{A}, \texttt{K}, \texttt{TC}, \texttt{P}, and so on).

\section{The reference and the update procedure}\label{sec:3}

\texttt{lean-\allowbreak{}payroll-\allowbreak{}ca} is a public Lean 4 project that calculates federal and provincial income tax, CPP, QPP, EI, and QPIP for every province and territory, for pay dates from 2024 to 2027: salary, bonuses, retroactive increases, commissions, variable pay, year-to-date maximums, and moves between Quebec and another province. It also covers employer contributions and year-end slips, which this paper does not evaluate. At the commit we cite for the build, it has about 28,000 lines of Lean, of which 3,200 are the rules and much of the rest is generated test data. The first commit is dated 15 December 2026.

Large language models helped us parse the formula guides and public information pages of CRA and Revenu Québec. \textbf{The rules were then encoded in Lean, reviewed by a person, and tested against the two official calculators.} A script entered the cases into PDOC, and we typed the Quebec cases into WebRAS by hand.

\subsection{Parts}\label{sec:3.1}

\textbf{Amounts as data.} Each edition is one JSON file, \texttt{amounts/\allowbreak{}\textless{}yyyy-\allowbreak{}mm\textgreater{}.\allowbreak{}json}, with about 300 values: every rate, threshold, constant, and maximum, and for each province which variant of a rule it uses. A script generates the edition's Lean definitions from the file. A maintainer does not write Lean to enter an edition's amounts.

\textbf{Rules as Lean definitions.} The formulas are ordinary Lean functions over integers, in \texttt{TaxLean/\allowbreak{}Rules/\allowbreak{}}. Each takes the edition as an argument, so a new edition runs through the same rules.

\textbf{The document comparison.} A script reads the agencies' documents and records every amount they print, with the table, row, and column. A second script, \texttt{check\_\allowbreak{}amounts.\allowbreak{}py}, compares the edition's file with that record: every amount, in every place a document prints it. For the January 2027 edition, that is 117 distinct amounts in 160 places, where a list such as a province's bracket thresholds counts as one amount. The check fails if the edition lacks an amount printed in a document. The maintainer types the amounts from the document, and the script reads the document independently, so the check compares two readings.

\textbf{Proofs for each edition.} For every edition, Lean proves a fixed list of properties of its amounts (\texttt{Verified}), including these: each published \texttt{K} is the exact constant rounded to the dollar; the published formula is within 50 cents of the tax computed from the brackets; thresholds and rates rise; and the published maximums match the ceilings and rates. One line per edition invokes the proof (Listing 1). If an amount breaks a property, that line fails to build and names the property.

\textbf{Proofs for any amounts.} Other theorems hold for every edition, including ones not yet written: income tax is never negative, and contributions never pass the annual maximum, for every request the calculation accepts.

\begin{figure}[t]
\hrule\smallskip
{\scriptsize\begin{alltt}
amounts/2027-01.json

"federal": \{
  "A": [0, 60044, 120088, 186157, 265203],
  "R": ["0.1400", "0.2050", "0.2600",
        "0.2900", "0.3300"],
  "K": [0, 3903, 10508, 16092, 26701], ... \},
"cpp": \{ "ympe": "76700", "exemption": "3500",
  "rate": "0.0575", "maxTotal": "4209.00", ... \}

TaxLean/Editions/Jan2027/Verified.lean

theorem verified : Verified jan2027 := by
  verify_edition jan2027

TaxLean/Claims.lean

theorem editions_verified : \ensuremath{\forall} e \ensuremath{\in} editions,
  Verified e \ensuremath{\land}
  QuebecTax.TableVerified e.quebec.brackets \ensuremath{\land}
  Quebec.Verified e \ensuremath{\land} Employer.Verified e
\end{alltt}}
\smallskip\hrule\smallskip
\parbox{\columnwidth}{\footnotesize\textbf{Listing 1.} The January 2027 amounts as data (excerpt), the one-line proof for that edition, and the statement for every edition.}
\end{figure}

\textbf{Recorded calculator results.} The repository stores the answers PDOC gave for 3,891 pays and WebRAS for 93. A script turns the 3,961 that the rules reproduce into Lean \texttt{example}s (4,843 for PDOC and 389 for WebRAS), each stating that the rules, with that calculator's departures switched on, give the calculator's answer to the cent, and the build proves all of them.

\textbf{Departures as switches.} Where a calculator does something other than the published formula, the reference has a named switch that is off by default. A request specifies the published rules, all of one calculator's departures, or a list of them.

\textbf{The oracle and the vectors.} The project builds a command-line oracle that answers requests in JSON. An export script runs it to produce 9,619 conformance vectors, each a request with its expected answer, and another 289 requests that must be refused. Libraries in other languages test against both, including two public ones in Rust and Elixir.

\subsection{The procedure}\label{sec:3.2}

A maintainer adds an edition by following the repository's maintenance guide:

\begin{enumerate}
\item
  Save the document, record its checksum, and extract its printed amounts with the parsing script.
\item
  Copy the newest edition's file, set its name and date, and enter the amounts from the document.
\item
  Run the document comparison, then generate the Lean amounts.
\item
  Add the edition to the list of editions and to the six files with per-edition content.
\item
  Build. Every per-edition proof must hold.
\item
  Record PDOC results for every province and territory, generate the tests, and build again. A failure here means that a rule changed and not only an amount.
\item
  Raise the version, build the oracle, export the vectors, and bring the documentation's counts in line.
\end{enumerate}

\begin{figure*}[t]
\centering\includegraphics[width=\textwidth]{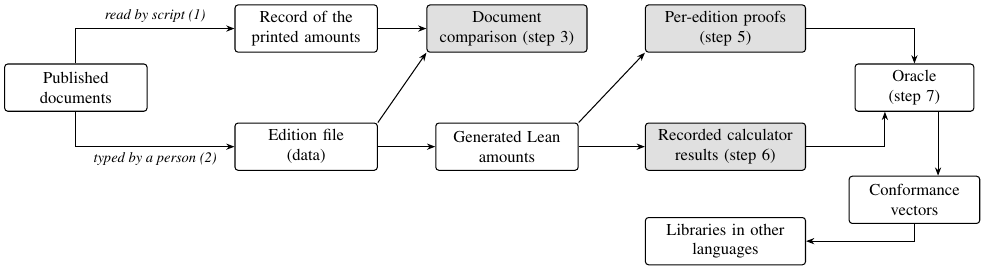}
\caption{The update procedure and the check that guards each step. Shaded boxes are checks. Step numbers are those of Section~\ref{sec:3.2}.}\label{fig:1}
\end{figure*}

Most steps end in a check, so a mistake stops the update close to where it was made (Fig.~\ref{fig:1}).

\subsection{The checks}\label{sec:3.3}

The process is deterministic because every check gives the same verdict each time it runs on the same files (Table~\ref{tab:1}).

\begin{table*}[t]
\caption{The checks a new edition passes through}\label{tab:1}
\centering\footnotesize\renewcommand{\arraystretch}{1.18}
\begin{tabularx}{\textwidth}{@{}lLLl@{}}
\toprule
\textbf{Check} & \textbf{Compares} & \textbf{With} & \textbf{Run by} \\
\midrule
Document comparison & every amount of the edition & each place the published document prints it & CI \\
Per-edition proofs & each published constant and maximum & the rates, thresholds, and ceilings it follows from & the build \\
Recorded calculator results & the rules with each calculator's departures on & what the calculator answered & the build \\
Calculator results exist & each edition & results for every province and territory, some with year-to-date amounts & CI \\
Vector drift & regenerated conformance vectors & the committed ones & CI \\
\bottomrule
\end{tabularx}
\end{table*}

A fresh copy of the repository passes all 11 steps of its continuous integration (CI). The build has 3,053 theorems, no \texttt{sorry}, \texttt{admit}, \texttt{native\_\allowbreak{}decide}, or \texttt{axiom} declaration, and uses only Lean's three standard axioms (\texttt{propext}, \texttt{Quot.\allowbreak{}sound}, \texttt{Classical.\allowbreak{}choice}).

The proofs establish that an edition's amounts are consistent with one another. The document comparison ties those amounts to the published text, and the calculator results tie the rules to what the agencies' own calculators return.

\section{Where the calculators depart from the formulas}\label{sec:4}

For some pays, PDOC or WebRAS returns a different amount from the one the published formulas give. In most of these cases we were able to identify the rule the calculator was using, and we added it to the reference as a named option, called a departure, that is off by default. CPP on a bonus is one example. T4127 calculates CPP on the regular pay and the bonus combined, after subtracting one basic exemption. PDOC deducts no CPP at all when the regular pay alone is at or below the exemption, however large the bonus is. For an Ontario employee who is paid \$67.30 a week and receives a \$10,000 bonus in January 2027, the published formula gives \$575.00 of CPP and PDOC returns \$0.00.

\begin{table*}[t]
\caption{Recorded calculator results against the published formulas}\label{tab:2}
\centering\footnotesize\renewcommand{\arraystretch}{1.18}
\begin{tabularx}{\textwidth}{@{}lRRRRR@{}}
\toprule
\textbf{Calculator} & \textbf{Answered} & \textbf{Reproduced} & \textbf{Matches the published formulas} & \textbf{Matches only with departures on} & \textbf{Matches neither} \\
\midrule
PDOC (CRA) & 3,891 & 3,868 & 2,839 & 1,029 & 23 \\
WebRAS (Revenu Québec) & 93 & 93 & 50 & 43 & 0 \\
\textbf{Both} & \textbf{3,984} & \textbf{3,961} & \textbf{2,889} & \textbf{1,072} & \textbf{23} \\
\bottomrule
\end{tabularx}
\end{table*}

Of the 3,984 recorded results, 2,889 match the published formulas to the cent. Another 1,072 differ from the published formulas but match to the cent once the calculator's departures are switched on. We switch on all of a calculator's departures for every one of its cases and adjust nothing case by case, so the same 20 rules explain all 1,072 differences. Because we worked out the departures from these same recorded results, the 3,961 matches describe how the calculators behave and are not an independent validation of the rules.

The remaining 23 results, all from PDOC, do not match the reference with the departures on or off. In eight of them, PDOC appears to ignore Quebec tips, or benefits taxed only in Quebec, in part of its calculation for a bonus or a retroactive increase, and the amounts differ by up to \$292.31. The other 15 differ by one or two cents, and we have not found the cause. The repository lists all 23, and the tests skip them.

Table~\ref{tab:2} includes every calculator result we could read, whether or not it matched. We sent PDOC 4,052 requests, and 161 of them gave us no amounts to compare. PDOC's input form rejected 128 of these before calculating anything, because they contained values it does not accept. In 81, the year-to-date earnings or contributions were over the annual limits or inconsistent with each other. Another 28 were commission payments with expenses of zero, 10 had deductions larger than the payment they applied to, and 9 had personal claim amounts below the minimum. For the other 33, our script reached the result page but could not read the amounts on it. These 161 requests say nothing about whether the reference agrees with PDOC, and the repository keeps a record of each one.

We chose most cases to find differences: at annual maximums, with bonuses, or after a move between provinces, so these counts are not error rates for real payrolls. For regular pay well below the maximums, with no bonus and no move, the repository's notes list six departures that apply, one of them only in 2024.

The repository classifies six of the departures as probable calculator errors, where the published text is clear and the calculator does something else. On 17 December 2026, we submitted nine reports to CRA and one to Revenu Québec, about WebRAS withholding no tax on a small lump sum. The repository's error log lists each report with its date (Table~\ref{tab:12}). Neither agency has acknowledged receipt, and we may not get an answer, so all ten remain suspected errors, and any of them may turn out to be intended. The reference keeps the published formula and the calculator's behaviour separate, so a provider can test against either one.

\section{Evaluation method}\label{sec:5}

We understand that payroll teams may hesitate to automate this verification and will want to know how much confidence they can place in Lean proofs and automated checks when people's pay depends on the result. To find out, we made the mistakes a maintainer could make when entering an edition and recorded which checks rejected them.

We took the January 2027 edition and left each of its 129 changed amounts at the old value, as happens when a maintainer misses a line. Other runs changed a digit, moved a decimal point, put a correct value in the wrong province or field, or left an amount out, for 239 wrong amounts in all. We also put back old rules, selected the wrong variant of a rule, and altered the formulas themselves to test the same checks beyond amounts. The classes of error were fixed in writing before the first run.

Because the checks run separately, the results show which mistakes would get through if a provider skipped one of them, or tested only against the official calculators.

A second operator, an AI agent working from the published documents, entered the January 2027 edition again, and we compared the two entries value by value. We then put the same classes of mistakes into \texttt{payroll-\allowbreak{}ca-\allowbreak{}rs}, a public Rust library tested against the reference (\href{https://github.com/amacgregor/payroll-ca-rs}{github.com/amacgregor/payroll-ca-rs}). A payroll platform would adopt the reference in much the same way.

The reference is public, so any payroll team can enter an edition and run the same checks. Appendix~\ref{app:A} lists the versions we used, and Appendix~\ref{app:B} has notes on the runs.

\subsection{Error classes}\label{sec:5.1}

\begin{table*}[t]
\caption{Error classes, fixed before the runs}\label{tab:3}
\centering\footnotesize\renewcommand{\arraystretch}{1.18}
\begin{tabularx}{\textwidth}{@{}p{2.7cm}LLr@{}}
\toprule
\textbf{Class} & \textbf{What is seeded} & \textbf{How seeds were chosen} & \textbf{Seeds} \\
\midrule
A. Stale amount & An amount left at the previous edition's value & Every amount that differs between July 2026 and January 2027 & 129 \\
B. Transcription error & One digit changed, two digits swapped, or the decimal point moved & Random amounts, fixed random seed & 60 \\
C. Misplaced amount & A correct value in the wrong field: two provinces or two neighbouring entries swapped & Random pairs, fixed random seed & 40 \\
D. Amount left out & A key removed from the edition & Random keys, fixed random seed & 10 \\
E. Missed rule change & A rule that changed between editions, put back & Every rule change found in the six editions & 6 \\
G. Outside declared coverage & A province's rule variant, or a calculator setting, set wrong & Each kind the maintenance guide says the checks do not cover & 20 \\
F, H. Wrong formula & Rounding changed; a boundary (\texttt{\ensuremath{\le}} for \texttt{\textless{}}); an operator; a variable; a dropped term; \texttt{min} for \texttt{max} & 10 of each kind, drawn with a fixed random seed from the 1,480 places in the rules where one applies & 60 \\
\bottomrule
\end{tabularx}
\end{table*}

The claim covers classes A to D, the wrong amounts, while classes E to H test rules, settings, and formulas. Class H reflects our experience that the serious errors start with a person misreading a formula.

Class A is exhaustive, so no stale amount was picked for being easy to catch. Classes B, C, D, F, and H were sampled with a fixed random seed. Each plan was written to a file and hashed before its run.

\subsection{Runs in the reference}\label{sec:5.2}

We applied one error (a seed) at a time to a clean clone at a pinned commit and ran every check even when an earlier one had already failed. The columns of Table~\ref{tab:4} therefore count what one check stops with no help from the others.

The runs covered the document comparison, the generator, the per-edition proofs, the recorded results of each calculator, and the rest of the build. For every seed that passed the build, we also rebuilt the oracle, regenerated the vectors, and ran the remaining CI steps.

Because the calculator tests are generated from the edition, we regenerated them from the changed edition, as step 6 requires, for every amount seed that the generator accepts and that the PDOC results had not already rejected.

For the formula changes that passed every step, we asked whether the change can alter an answer at all. We compared the changed oracle with the unchanged one on 78,227 generated requests, and then on 3,582 requests that we wrote by hand after reading each changed line. The second set was targeted, so it shows that a change can alter an answer, not how often it would.

\subsection{Catching errors in a downstream library}\label{sec:5.3}

A payroll provider can keep its own calculation code and use a correct reference to catch mistakes in it. We tested this by putting 179 wrong amounts and 60 changed formulas into \texttt{payroll-\allowbreak{}ca-\allowbreak{}rs} while leaving the reference untouched. We then ran the library against the reference's conformance vectors and compared its answers with the reference's oracle on 20,000 random requests. The library's own unit tests ran separately to show how many more errors the reference catches.

\subsection{The replay}\label{sec:5.4}

\emph{Entering an edition again.} A second operator entered the January 2027 edition from the documents, without looking at the repository's file for that edition or at the script's record of the documents. The operator fetched T4127 again and ran the reading script again. For Quebec, the operator typed the amounts from the guide we supplied, which was the French edition. The script reads only the English one, so that reading was not replayed.

\emph{Adding an edition.} The operator added an edition for July 2027 by steps 2 to 7, with the amounts of January 2027, no document, and no recorded calculator results, because no July 2027 document exists yet. The test is whether the procedure rejects such an edition, and whether following the written steps is enough.

The second operator was an AI coding agent, which also wrote and ran the evaluation scripts under our direction, so the second entry is a partially independent replay.

\subsection{Baseline}\label{sec:5.5}

The column ``calculator results'' in the tables is the baseline: the errors stopped by calculator testing alone, with this repository's recorded cases.

\section{Results}\label{sec:6}

\subsection{Wrong amounts}\label{sec:6.1}

\begin{table*}[t]
\caption{Seeded amount errors in the January 2027 edition}\label{tab:4}
\centering\footnotesize\renewcommand{\arraystretch}{1.18}
\begin{tabularx}{\textwidth}{@{}lRRRRRRRR@{}}
\toprule
\textbf{Seeded error} & \textbf{Seeds} & \textbf{Document comparison} & \textbf{Proofs} & \textbf{PDOC results} & \textbf{WebRAS results} & \textbf{Any check} & \textbf{Document comparison alone} & \textbf{No check} \\
\midrule
A. Stale amount & 129 & 129 & 95 & 93 & 12 & 129 & 11 & 0 \\
B. Changed digit & 22 & 22 & 13 & 14 & 1 & 22 & 1 & 0 \\
B. Moved decimal point & 19 & 19 & 15 & 15 & 2 & 19 & 1 & 0 \\
B. Swapped digits & 19 & 19 & 16 & 17 & 1 & 19 & 0 & 0 \\
C. Right value, wrong province & 20 & 20 & 20 & 20 & 0 & 20 & 0 & 0 \\
C. Right value, neighbouring entry & 20 & 20 & 19 & 19 & 1 & 20 & 0 & 0 \\
D. Amount left out & 10 & 10 & 0 & 0 & 0 & 10 & 0 & 0 \\
\textbf{All} & \textbf{239} & \textbf{239} & \textbf{178} & \textbf{178} & \textbf{17} & \textbf{239} & \textbf{13} & \textbf{0} \\
\bottomrule
\end{tabularx}
\par\smallskip\parbox{\textwidth}{\footnotesize Each column counts the seeds that one check rejects by itself.}
\end{table*}

The document comparison rejected all 239 seeded amount errors, so none passed every check.

Sixteen seeds, the 10 in class D and six in class B, stopped at the generator, which no longer recognized the file. The proofs and calculator results were not built for those, so their zeros are not misses.

Thirteen errors were rejected by the document comparison alone. Eleven of them are stale amounts: three of the four values that set the federal basic personal amount, the basic amount of five provinces and territories, Quebec's basic amount, Quebec's top bracket threshold, and the QPIP maximum insurable earnings. The other two are transcription errors in a basic amount.

The proofs do not constrain basic amounts, and a recorded calculator case tests one only if the case left the claim amount out, so that the edition's own amount was used. For January 2027, 282 recorded PDOC tests take the basic amount from the edition, 275 of them for Ontario. A stale federal maximum or a stale Ontario amount therefore fails hundreds of recorded results, while a stale amount for Saskatchewan fails none.

\subsection{Repeating the entry}\label{sec:6.2}

\begin{table}[t]
\caption{The January 2027 edition entered again from the documents by a second operator}\label{tab:5}
\centering\footnotesize\renewcommand{\arraystretch}{1.18}
\begin{tabularx}{\columnwidth}{@{}L>{\raggedleft\arraybackslash}p{1.1cm}>{\raggedleft\arraybackslash}p{2.1cm}@{}}
\toprule
\textbf{Document} & \textbf{Amounts entered} & \textbf{Differ from the repository's file} \\
\midrule
T4127, 124th edition, fetched and read again & 238 & 0 \\
TP-1015.F, January 2027 (French edition; script reading not replayed) & 32 & 0 \\
\bottomrule
\end{tabularx}
\end{table}

In this partially independent replay, the second entry matched the first in all 270 amounts, including the 129 that changed since July 2026. The edition file also holds 31 settings, such as which rule a province uses, which the operator did not enter again. The document comparison groups the 270 amounts into 102, because it counts a list once. The other 15 of its 117 are the same in every edition so far, so they are part of the rules.

\begin{table}[t]
\caption{An edition added with no document and no calculator results}\label{tab:6}
\centering\footnotesize\renewcommand{\arraystretch}{1.18}
\begin{tabularx}{\columnwidth}{@{}LL@{}}
\toprule
\textbf{Question} & \textbf{Result} \\
\midrule
Edition with no document & rejected \\
Edition with no recorded calculator results & rejected \\
Step 4 followed as written & builds first time \\
Edits needed that the procedure does not list & 1, flagged by CI \\
Listed edits of step 4 that the build enforces & 7 of 8; the eighth is an exception the procedure names \\
A hand-written record of a document & rejected, unless the checksum list is forged with it; the edition is still rejected for having no calculator results \\
\bottomrule
\end{tabularx}
\end{table}

CI requires recorded calculator results for every edition, so it rejects the July 2027 edition, which has none, with a message that names it.

\subsection{Rule switches}\label{sec:6.3}

\begin{table*}[t]
\caption{Seeded rule switches and settings}\label{tab:7}
\centering\footnotesize\renewcommand{\arraystretch}{1.18}
\begin{tabularx}{\textwidth}{@{}lRRRRRRR@{}}
\toprule
\textbf{Seeded} & \textbf{Seeds} & \textbf{Document comparison} & \textbf{Proofs} & \textbf{Calculator results} & \textbf{Generator or another build module} & \textbf{Rejected} & \textbf{Pass; only vector drift differs} \\
\midrule
Rule changes of past editions put back & 6 & 1 & 0 & 2 & 1 & 3 & 3 \\
A province's rule or claim rule switched & 6 & 0 & 0 & 4 & 0 & 4 & 2 \\
Calculator settings & 12 & 0 & 0 & 12 & 0 & 12 & 0 \\
Other rule switches & 2 & 0 & 0 & 0 & 1 & 1 & 1 \\
\textbf{All} & \textbf{26} & \textbf{1} & \textbf{0} & \textbf{18} & \textbf{2} & \textbf{20} & \textbf{6} \\
\bottomrule
\end{tabularx}
\end{table*}

The checks rejected 20 of the 26 switches, one of them through both the document comparison and the PDOC results. Two others stopped elsewhere: the generator failed on Nova Scotia's claim rule switched in July 2025 (\texttt{fixed} to \texttt{slide}), and switching off the January 2027 credit floor broke another module of the build.

Six of 26 pass the document comparison, the proofs, and both calculators' recorded results: the rule for Manitoba's claim amount (in two editions), the rule for Yukon's, a credit floor in the January 2025 edition, and a Quebec rule for the workers' deduction (in two editions). Three of the six are real rule changes of past editions, put back.

All six change the conformance vectors, so the CI step that compares regenerated vectors with the committed ones fails. That step protects only editions with committed vectors, which a new edition does not have, and a maintainer who regenerates the vectors commits the change with them. These six would therefore get through in a yearly update.

The calculator results miss them because of what the recorded cases cover:

\begin{itemize}
\item
  The recorded results test the rules with the calculator's departures switched on. Where a calculator departs from a published rule, its results constrain the calculator's version and say nothing about the published one. This applies to the credit floor, which PDOC's own way of computing the credit bypasses, and to the workers' deduction, where WebRAS always allows the full year's maximum.
\item
  The claim rules for Manitoba and Yukon act only when a request has the reference work out the claim amount from income, and no recorded calculator case does.
\end{itemize}

\subsection{Changed formulas}\label{sec:6.4}

\begin{table*}[t]
\caption{Sixty changed formulas, by kind of change and by what rejects them}\label{tab:8}
\centering\footnotesize\renewcommand{\arraystretch}{1.18}
\begin{tabularx}{\textwidth}{@{}p{6.2cm}RRRRRRR@{}}
\toprule
\textbf{Outcome} & \textbf{Rounding} & \textbf{Boundary} & \textbf{Dropped term} & \textbf{\texttt{min} for \texttt{max}} & \textbf{Operator} & \textbf{Variable} & \textbf{All} \\
\midrule
Rejected by Lean's type checker & 0 & 0 & 0 & 0 & 0 & 2 & 2 \\
Rejected by a proof only & 3 & 1 & 1 & 1 & 2 & 1 & 9 \\
Rejected by a fixed test case only & 0 & 0 & 0 & 2 & 1 & 0 & 3 \\
Rejected by a proof and a fixed test case & 0 & 0 & 0 & 1 & 1 & 0 & 2 \\
Rejected by a calculator's results only & 5 & 0 & 2 & 3 & 2 & 1 & 13 \\
Rejected by a calculator's results and a fixed test case & 0 & 0 & 0 & 2 & 1 & 0 & 3 \\
Passes the build; vector drift or a later CI step differs & 1 & 1 & 3 & 1 & 0 & 3 & 9 \\
\textbf{Passes every CI step} & 1 & 8 & 4 & 0 & 3 & 3 & \textbf{19} \\
Seeds & 10 & 10 & 10 & 10 & 10 & 10 & 60 \\
\bottomrule
\end{tabularx}
\end{table*}

The build rejects 32 of the 60 changed formulas, 13 of them only because a recorded calculator result disagrees. Nine more pass the build and fail a later step: six only change stored vectors, and three also break the exporter or the oracle's own test. The vector comparison helps here because the formulas are shared with earlier editions, whose vectors are committed. A formula used only by a new edition would not have that protection, and we did not seed one. The remaining 19 pass every check.

Proofs reject at least 11 of the 32. A proof covers every input, or a whole table of an edition, while a fixed test case checks the answer for one input. At least eight formulas fail on a fixed case, either a worked example from an official guide or a case kept in the repository, and at least 16 fail on recorded calculator results. Three are stopped only by the worked examples in Revenu Québec's guide. Lean's type checker refuses the other two, because the changed line no longer makes a valid formula.

\begin{table}[t]
\caption{The 19 changed formulas that pass every CI step}\label{tab:9}
\centering\footnotesize\renewcommand{\arraystretch}{1.18}
\begin{tabularx}{\columnwidth}{@{}Lr@{}}
\toprule
\textbf{What the change does} & \textbf{Seeds} \\
\midrule
Changes an answer under the published rules & 4 \\
Changes an answer under a calculator's rules & 5 \\
Changes an answer only under a mix of departures that no named rule set uses & 4 \\
Changes a value that the oracle never prints or calls & 3 \\
Cannot change any answer & 3 \\
\bottomrule
\end{tabularx}
\end{table}

Nine of the 60 changed formulas pass every check and change a deduction under a rule set in practical use. The 19 that pass are at boundaries, in calculator-mode formulas, in the bonus formulas, or in definitions the calculation does not use.

\emph{Boundaries.} Eight of 10 boundary changes pass everything, because a boundary change differs at one exact amount. Where a flat rate applies up to and including a limit, changing \texttt{\ensuremath{\le}} to \texttt{\textless{}} turns \$528.43 of tax into \$0 for an employee whose annual income is exactly Quebec's basic amount, and for nobody else. No recorded case uses that amount, and none of the 78,227 generated requests did either. Three boundary changes have no effect at all: in two, both branches give the same value at the boundary, and the third is in a property that only proofs use.

\emph{Calculator-mode formulas.} Nine of the 19, four of them also at boundaries, are in formulas that run only when a departure is switched on. Recorded results cover a calculator's full set of departures, not each one, and not the parts a calculator refuses to answer.

\emph{Bonus formulas.} Three changes are in the tax on a bonus, in the credits for EI and QPIP premiums, and they alter answers under the published rules. No recorded case or stored vector shows the difference, and fewer than one in 1,000 of our generated requests did.

\emph{Unused definitions.} The reference defines a second method for the tax on a Quebec lump sum, with a theorem that it is never negative and eight examples. The calculation never calls it, so the oracle and the vectors do not reach it. Two changes to it alter its result (one from \$554.48 to \$752.50), and no downstream test detects them. A library that follows the vectors gets no test of that method. A third change is in a total-tax value that the oracle never prints.

\subsection{Comparison with calculator testing alone}\label{sec:6.5}

\begin{table*}[t]
\caption{Seeds rejected, by what was seeded and by which check}\label{tab:10}
\centering\footnotesize\renewcommand{\arraystretch}{1.18}
\begin{tabularx}{\textwidth}{@{}lRRRRRR@{}}
\toprule
\textbf{Seeded} & \textbf{Seeds} & \textbf{Calculator results alone} & \textbf{Document comparison alone} & \textbf{Proofs alone} & \textbf{Document comparison and build together} & \textbf{With vector drift and later CI steps (needs committed vectors)} \\
\midrule
Amounts (A to D) & 239 & 188 & 239 & 178 & 239 & 239 \\
Rule switches (E, G) & 26 & 18 & 1 & 0 & 20 & 26 \\
Formulas (F, H) & 60 & at least 16 & 0 & at least 11 & 32 & 41 \\
\bottomrule
\end{tabularx}
\par\smallskip\parbox{\textwidth}{\footnotesize The columns marked ``alone'' count what one check rejects by itself.}
\end{table*}

For amounts, testing against the recorded calculator results alone stops 188 of 239 errors, a little under four in five (178 by PDOC and 17 by WebRAS, with seven stopped by both). The proofs stop 22 that the calculator results do not, and the calculator results stop 32 that the proofs do not. The document comparison is the only check that stops all of them.

For rules and formulas, the document comparison is almost no help, because it covers only amounts. The calculator results stop most of the rule switches, where the proofs stop none. For formulas, neither is enough alone: the calculator results stop at least 16 of 60 and the proofs at least 11. Both figures are lower bounds, because a change rejected by a proof beside the formula stops the later modules from building, so we cannot say whether a calculator result would also have rejected it. The last column adds the vector drift check, in which CI compares regenerated vectors with the committed ones, and it raises the rejected rule switches from 20 to all 26. That total applies only to editions whose vectors are already committed. A new edition has none, so its figure is 20 of 26.

\subsection{Errors caught in a downstream library}\label{sec:6.6}

\begin{table*}[t]
\caption{The same error classes seeded in \texttt{payroll-\allowbreak{}ca-\allowbreak{}rs}}\label{tab:11}
\centering\footnotesize\renewcommand{\arraystretch}{1.18}
\begin{tabularx}{\textwidth}{@{}lRRRRRRR@{}}
\toprule
 & \textbf{Seeds} & \textbf{Does not compile} & \textbf{Conformance vectors} & \textbf{Comparison with the oracle} & \textbf{Either} & \textbf{Library's own tests} & \textbf{Nothing} \\
\midrule
Amounts & 179 & 0 & 161 & 157 & 169 & 32 & 10 \\
Formulas & 60 & 5 & 44 & 54 & 54 & 13 & 1 \\
\textbf{All} & \textbf{239} & \textbf{5} & \textbf{205} & \textbf{211} & \textbf{223} & \textbf{45} & \textbf{11} \\
\bottomrule
\end{tabularx}
\end{table*}

Testing against the reference caught 223 of the 239 errors seeded in the library, while the library's own unit tests caught 45. The 10 remaining amount errors are all upper bracket thresholds: neither the vectors nor the random requests include an income that high. One formula change also passes, at the \$20,000 boundary in Ontario's health premium. Both branches give a premium of \$0 there, so the change cannot alter an answer.

In practice, this library would not accept those 10 errors. Its amounts file is generated from the reference, and CI checks that the two match, so a hand edit like our seeds would be rejected before any test ran. A library that keeps its own copy of the amounts has no such protection.

\section{Discussion}\label{sec:7}

\subsection{Role of the Lean proofs}\label{sec:7.1}

The Lean proofs can find a wrong amount without looking at the published document or a calculator. They test whether an edition's amounts agree with one another, for example whether each published \texttt{K} follows from the rates and thresholds, and when one does not, the build names the failed property. They run as soon as the amounts are entered, before anyone has recorded a calculator result for the new edition. On their own, they rejected 178 of the 239 seeded errors, including 22 that the recorded calculator results did not reject.

That independence matters because the document comparison can only be as good as its reading of the document. It rejected all 239 seeded errors, including every one that the proofs rejected, and it does not need Lean. But if the script and the person misread an amount in the same way, or the document itself prints it incorrectly, the comparison passes because the two sides agree. The proofs and the calculator results do not use that reading, and together they rejected 210 of the 239 errors, with another 16 stopped by the generator (Table~\ref{tab:4}). We did not seed an error on both sides, so this is an inference from the separate columns.

Proofs also cover cases that no test tries. A recorded result checks one pay, while a theorem can hold for every request the calculation accepts, in every edition, including ones not yet written. We proved, for example, that contributions never pass the annual maximum. When we changed the formulas themselves, a proof was the only check seen to reject 9 of the 60 changes. The proofs do have gaps: none of them constrains the basic amounts, which make up most of the 13 errors stopped by the document comparison alone.

The Rust library's amounts are generated from the reference, and the reference's vectors stopped 161 of the 179 amount errors seeded there. An executable specification, in Lean or in any other language, gives a downstream library something to test against, which a data file and a comparison script do not.

\subsection{Alternatives to Lean}\label{sec:7.2}

We chose Lean to find out where applying it makes sense, and we wanted to measure its benefits and its limits on a problem that we already knew well and that suited mathematical proof. Payroll deductions met both conditions, because the agencies publish the rules as formulas and many of the constants follow by arithmetic from the rates and thresholds.

Most of the same checks can be built in an ordinary language. A Python or Rust script can check each \texttt{K}, compare the amounts with the documents, run the recorded cases, and export vectors, and property-based tests can add random inputs. Lean adds theorems that cover every input and every edition, and a build that stops when a proved property no longer holds. The cost is that fewer people can read rules written in Lean. We have not built the version without Lean, so we cannot say how much less it would stop.

\subsection{Translating formulas into Lean}\label{sec:7.3}

A person has to review every translation from a published formula into Lean, because Lean proves properties of the formula it is given. If the formula was misread, the proofs can still hold for the wrong version. Calculator results and the guides' worked examples expose a misreading, since they come from the agency and not from the translation: 13 of the 60 changed formulas were caught only by a recorded calculator result. When a formula is added or changed, a provider should have a second person read it against the guide and should record calculator results that exercise it, including at its boundaries.

We plan to add two kinds of test that would stop some of the rule and formula errors that still get through: cases recorded exactly at each boundary where a flat rate ends, and vectors for the unused method.

\subsection{Application to employment standards}\label{sec:7.4}

The same structure (rules as Lean definitions with proofs, an oracle, and vectors) is used in \texttt{lean-\allowbreak{}employment-\allowbreak{}ca} for employment standards: minimum wage, overtime, holiday pay, and vacation pay under the Canada Labour Code and each province and territory. Its rules are spread over several documents for each province. That reference builds with no admitted proof, and its tests hold 116 figures published on government pages. The structure carried over to a second body of law, although we have not yet replayed an update there.

\section{Threats to validity}\label{sec:8}

\subsection{Internal validity}\label{sec:8.1}

\emph{Independence.} We built the reference and also evaluated it, and one AI agent both seeded the errors and proposed the fixes. We could therefore have favoured errors that the checks were likely to catch. For amounts, we limited that risk by leaving every changed January 2027 amount at its old value in turn, and by drawing the other amount errors at random with a fixed seed, so that anyone can repeat the draw. The places for the formula errors were drawn the same way, but the evaluator chose the six kinds of change. An outside team repeating the evaluation with its own errors would give a stronger test.

\emph{Two versions of the reference.} We seeded the errors in one version of the reference, fixed the problems they exposed, and then repeated part of the evaluation on the fixed version. We repeated the build, the replay, and the 239 amount errors, which were all rejected again. We did not repeat the rule and formula errors, so those results describe the earlier version. Between the two versions, no definition was edited or removed and the stored answers stayed the same, but proofs were added (2,951 theorems became 3,053), so the later version might reject some errors that passed in the earlier one.

\emph{The document record.} The repository does not include the agencies' documents. It holds a record of the amounts printed in them and a list of checksums, and CI compares each edition with that record. If someone falsified both the record and the checksums, CI would not notice, and only a person with the original documents could rebuild the record and find the change.

\subsection{Construct validity}\label{sec:8.2}

\emph{Seeded and real errors.} We have no record of real year-end mistakes to compare with. The ones we have seen in practice were incorrectly coded formulas and missed edge cases, such as an employee who moves to another province, a death, or a change in employment that requires a record of employment (ROE). Many changes had to be applied in a short time, and the formulas use names such as \texttt{K}, \texttt{A}, and \texttt{V} instead of descriptive ones, which makes them hard for people to parse. Classes F and H seed wrong formulas, but no class targets those edge cases. The reference covers moves between Quebec and another province but does not cover deaths or the ROE. The literature is divided on how well seeded faults stand in for real ones \cite{r6,r7}.

\emph{One replay, one operator.} Repeatability rests on one second entry of one edition by one operator, an AI agent that had already seen a few of the 2027 values while seeding errors. The reading of the Quebec guide by script was not replayed. Steps 1 and 6 were not run for a new edition: no later document exists, and recording PDOC results would have sent requests to CRA's live calculator.

\subsection{External validity}\label{sec:8.3}

\emph{Age of the reference.} Its first commit is 15 December 2026, and all six editions were entered within about two weeks. It has not been through a live year-end, and nobody but us has maintained it.

\emph{The model and the statute.} The reference encodes the agencies' formula documents, not the Income Tax Act or the regulations. Whether the documents follow the law is outside this paper.

\emph{Document layouts.} The scripts that read T4127 and TP-1015.F-V depend on the layout of the agencies' pages and PDF files. If an agency changes a layout, someone has to change the script before the document comparison can run.

\emph{Not measured.} We did not measure the time saved, compare the procedure with a manual update, or assess any provider's compliance.

\section{Related work}\label{sec:9}

\textbf{Law as executable specification.} Catala \cite{r4} is a language designed for translating statutes into executable code, built on default logic so that the code follows the structure of the text. Its authors prove one step of the compiler correct in F* and say that the proof does not cover every feature and that the production compiler does not use the verified code. They encode part of section 121 of the US Internal Revenue Code and the French family benefits, compare the second with the official simulator, and report a discrepancy they found in another implementation, OpenFisca, by reading its code. The phrase ``executable specification'' for law is theirs. Catala proves nothing about a statute's encoding, and the paper describes no mechanism for an amount that changes each year: amounts in its examples are literals in the code. Our work complements theirs, because we prove nothing about a language but do prove properties of one body of rules and its published numbers, and we study the yearly update. Their pilot study suggests that a wrong comparison is hard to see: they showed French law students code with a \texttt{\ensuremath{\le}} deliberately replaced by \texttt{\ensuremath{\ge}}, and two of seven readers found it.

Mlang \cite{r5} is the closest earlier work on a tax computation at full size. Its authors reverse-engineer a formal semantics for M, the French tax authority's own language for the income tax code, prove type safety of a core calculus in Coq, and build a compiler that achieves full conformance on 476 usable cases of the authority's private test suite for the 2018 code. Their ground truth is the authority's implementation and its tests. Ours is the published formula, and the authority's calculator is something we compare with and find to differ. Mlang's authors also had what Canadian payroll lacks: the official source code and an official test suite. They note that the suite is ``painstakingly constructed by hand by lawyers year after year'' and that the code is updated every year, but the paper treats one year and gives no procedure for the next. They test their tests by mutating test inputs and by fuzzing, not by seeding errors in the rules. Like Catala, Mlang proves a property of a language, not of the tax rules.

The per-edition proofs favour Lean over Catala, because they are statements about arithmetic over the published tables, for instance that each \texttt{K} is the exact constant rounded to the dollar. They need a prover for the encoded rules, which Catala does not offer. The recorded calculator results are checked by the same build as the proofs, so one command answers whether an edition agrees with everything the repository holds. Lean costs us readability, because Catala puts each rule beside the paragraph of law it encodes, and a lawyer or a payroll specialist can review it. A Lean definition named after T4127's symbols can be reviewed by fewer people. We did not write the same rules in Catala, so this is an argument and not a comparison.

\textbf{Checking an implementation against its document.} SIRNA \cite{r8} is the closest work we found on the step from a document to an encoding. Language models translate a natural-language rule into logical formulas, and an SMT solver either proves that an implementation agrees with them on every input in the stated range or returns an input where they differ. Its running example is Canada's federal income tax brackets, and its public benchmarks include 14 descriptions of Canadian brackets. Checking tax amounts against the text that states them, with a formal tool and for Canada, is therefore not new with us. SIRNA compares one description with one implementation at one time, and it covers bracket calculations over real numbers. We study the entry of each new edition, and the reference covers the whole deduction for a pay in cents, with the rounding the documents prescribe. SIRNA also compares the logic of a rule with its text, which our document comparison cannot do, and rules and formulas are where our checks are weakest.

\textbf{Testing legal software without a reference.} Tizpaz-Niari et al.~\cite{r9} test US tax preparation software with metamorphic relations between similar taxpayers, because no oracle exists. That is the alternative to our approach: test the real system directly and build no reference. It needs no formalization, and it cannot say what the right answer is, only that two answers are inconsistent. CUTECat \cite{r10} generates test cases that cover every branch of a Catala program. Our recorded cases were chosen by hand to find calculator differences, and 8 of our 10 boundary changes got past them, a gap that generated cases of that kind would address.

\textbf{Auditing Lean models.} Diffo \cite{r11} audits Lean models of existing programs by running the model and the program on shared inputs. Across 34 public Lean models, it reports 148 errors in 19 repositories, and in a survey of 279 Lean repositories that formalize software, it finds that 20 run the original and the model on shared inputs at all. Its argument is that the proof assistant checks only that the theorems hold of the model. Most of the faulty definitions it found had no theorem about them. It recommends differential testing of every executable definition, with the tests themselves checked by mutation.

We measured the same effect in our own work, where 19 of 60 changed formulas passed every check. Our ``original'' is a document rather than a program, so there is nothing to run the model against except the agencies' calculators and the guides' worked examples, and the reference compares against both in its build. Where Diffo plants mutants to test its harness, we plant them to test the whole set of checks, proofs included, and report which check stops each. The unused second method for Quebec lump sums is the case Diffo describes: a definition with a theorem and examples but no comparison with an outside result.

\textbf{Seeded faults.} Our method is mutation testing \cite{r12,r13} applied to a specification and its checks instead of a program and its tests. The three changed formulas that cannot change any answer are equivalent mutants, a known and undecidable problem \cite{r14}. Whether seeded faults stand in for real ones is an old question. Just et al.~\cite{r6} found that detecting generated mutants correlates with detecting real faults, with about one real fault in six not coupled to any mutant. Andrews et al.~\cite{r7} found that faults seeded by hand were harder to detect than real ones. Our amount seeds are closer to real faults than most: class A is every amount that actually changed, left stale. Our formula seeds are generated operator changes at random places, and we do not know how they compare with a person's misreading.

Mutating a formal specification to see whether the proofs notice has been done for other provers. mCoq \cite{r15} mutates Coq definitions and rechecks the proofs that depend on them. Surviving mutants pointed to weak or incomplete specifications. For Dafny, IronSpec \cite{r16} mutates specifications to find errors in them, while MutDafny \cite{r17} mutates the program to test whether its specification rejects the fault. For code verified with Lean and with a Python verifier, SWE-Proof \cite{r18} mutates reference implementations one operator at a time and requires that the mutants no longer verify, as a test that a specification is strong enough. In our searches, we found no study that seeds errors in a Lean specification of legal or tax rules. Our runs differ in what accompanies the proofs: we count a mutant as stopped if any check stops it, proofs or recorded outside results, and 13 formula changes were stopped only by a recorded outside result.

\textbf{Rules as code.} The OECD's working paper on rules as code \cite{r19} sets out the general case for governments publishing rules in machine-consumable form. In Canada, a discovery project at the Canada School of Public Service encoded the vacation pay rules of the Canada Labour Standards Regulations as a proof of concept \cite{r20}. OpenFisca \cite{r21}, an open-source engine for tax and benefit rules, already keeps each parameter as data with a value per start date and an optional reference to the legal source, apart from the formulas. Entering amounts as dated data is therefore not new, nor is checking an encoded tax rule against its document \cite{r8}. In our procedure, each amount is also checked against every place the document prints it, and the published constants are proved consistent with the rates and thresholds, and we measured what those checks stop.

\textbf{Buying the calculation.} A provider can license a payroll tax engine instead of maintaining the rules, and vendors' public pages describe research staff and notifications when rates change \cite{r22}. None that we found describes how its updates are tested, so a direct comparison is not possible.

\section{Conclusion}\label{sec:10}

Maintaining a payroll calculation engine in Canada is difficult and prone to error. The engine has to account for federal and provincial deductions, for Quebec's own rules, and for formulas that two agencies publish and revise on their own schedules, with no official machine-readable test suite to confirm that an update is right.

A repeatable, deterministic process can verify the amounts in each new edition. The edition is entered as data, and an automated build checks it against the published documents, the proofs, and the recorded results of the official calculators. In our evaluation, every wrong amount was stopped before it could reach a payroll system. The same checks cover changed rules and formulas only in part, so reviewers can spend their time on those.

The process could be expanded into a full continuous integration framework for payroll, in which a new edition is checked in the reference and then in every library that depends on it. Much of the tooling is already built and public: the reference in Lean 4, its oracle and conformance vectors, and example libraries in two languages, \href{https://github.com/amacgregor/payroll-ca-rs}{payroll-ca-rs} in Rust and \href{https://github.com/amacgregor/payroll-ca-ex}{payroll-ca-ex} in Elixir.

\section*{Acknowledgements}

We thank Dominik Blain, who contributed proofs to the reference that QPIP, second CPP, and second QPP contributions stay within their yearly maximums, and that income tax is never negative.

\appendices
\section{Reproduction}\label{app:A}

Table~\ref{tab:12} lists the public repositories and the commits used.

\begin{table*}[t]
\caption{Public repositories and commits}\label{tab:12}
\centering\footnotesize\renewcommand{\arraystretch}{1.18}
\begin{tabularx}{\textwidth}{@{}llL@{}}
\toprule
\textbf{Repository} & \textbf{Commit} & \textbf{Used for} \\
\midrule
github.com/amacgregor/lean-payroll-ca & 9b64a2f3678eefe2f8d6ace69ec4a746c06042cd & seeded errors (Tables~\ref{tab:4} and~\ref{tab:7}--\ref{tab:10}), the first replay (Table~\ref{tab:5}, Appendix~\ref{app:B}), the recount (Table~\ref{tab:2}) \\
github.com/amacgregor/lean-payroll-ca & f62c3b5b9c01aef3c3681799b7d354786d2f768f & the build facts of Section~\ref{sec:3.3}, Table~\ref{tab:1}, the amount seeds again, the second replay (Table~\ref{tab:6}) \\
github.com/amacgregor/lean-payroll-ca & c9db57639d21d91481ae787d25b2bdc7abf947ba & the log of calculator reports (Section~\ref{sec:4}), docs/calculator-errors.md \\
github.com/amacgregor/payroll-ca-rs & 826775250419a161425243154db444d36902b6bd & Table~\ref{tab:11} \\
github.com/amacgregor/lean-employment-ca & 708e210f214a8fd3bf0451e7462aefc4a6b1abbb & Section~\ref{sec:7.4} \\
\bottomrule
\end{tabularx}
\end{table*}

An AI coding agent wrote the evaluation scripts and ran them under our direction, on x86-64 Linux with Lean 4.37.0, Python 3.12, and, for the downstream library, Cargo 1.96.1. Every run was made in a clean clone.

The agent was Claude Code (Anthropic), and the commit history of the reference credits Claude Fable 5.2 and Claude Opus 5.5 as co-authors of its code and proofs. We reviewed the agent's plans, with Gemini 4 Neon (Google) as a second, adversarial reviewer, and we decided what was committed. Claude Opus 5.5 wrote and ran the evaluation and was the second operator in the replay. The agent also drafted this manuscript, last with Claude Opus 5.6, from our direction, edits, and comments. We reviewed the text and take responsibility for all of it.

The scripts, plans, and raw results are public at \href{https://github.com/amacgregor/executable-payroll-rules-evidence}{github.com/\allowbreak amacgregor/\allowbreak executable-payroll-rules-evidence}, and release 1.0.0 is archived on Zenodo (\href{https://doi.org/10.5281/zenodo.25802726}{doi.org/10.5281/zenodo.25802726}). Table~\ref{tab:13} lists the files behind each table.

\begin{table*}[t]
\caption{Scripts and raw results behind each table}\label{tab:13}
\centering\footnotesize\renewcommand{\arraystretch}{1.18}
\begin{tabularx}{\textwidth}{@{}lLL@{}}
\toprule
\textbf{Table} & \textbf{Script} & \textbf{Raw results} \\
\midrule
\ref{tab:1}, build facts & \texttt{e1b/\allowbreak{}run\_\allowbreak{}steps.\allowbreak{}sh}, \texttt{e1/\allowbreak{}axioms\_\allowbreak{}payroll.\allowbreak{}lean} & \texttt{e1b/\allowbreak{}} \\
\ref{tab:2} & \texttt{e8/\allowbreak{}recount.\allowbreak{}py} & \texttt{e8/\allowbreak{}recount.\allowbreak{}json} \\
\ref{tab:4}, \ref{tab:10} (amounts) & \texttt{e4/\allowbreak{}seed\_\allowbreak{}amounts.\allowbreak{}py}, \texttt{e4/\allowbreak{}amounts\_\allowbreak{}recheck.\allowbreak{}py}, \texttt{e4/\allowbreak{}amounts\_\allowbreak{}pdoc\_\allowbreak{}regenerated.\allowbreak{}py} & \texttt{e4/\allowbreak{}plan.\allowbreak{}json}, \texttt{e4/\allowbreak{}results-\allowbreak{}w{*}.\allowbreak{}jsonl}, \texttt{e4/\allowbreak{}amounts-\allowbreak{}recheck-\allowbreak{}f62c3b5.\allowbreak{}jsonl}, \texttt{e4/\allowbreak{}amounts-\allowbreak{}pdoc-\allowbreak{}regenerated.\allowbreak{}jsonl} \\
\ref{tab:5}, \ref{tab:6} & \texttt{e2/\allowbreak{}enter\_\allowbreak{}2027\_\allowbreak{}01.\allowbreak{}py}, \texttt{e2/\allowbreak{}enter\_\allowbreak{}quebec\_\allowbreak{}2027\_\allowbreak{}01.\allowbreak{}py}, \texttt{e2/\allowbreak{}count\_\allowbreak{}replay.\allowbreak{}py}, \texttt{e2/\allowbreak{}partB\_\allowbreak{}f62c3b5.\allowbreak{}py} & \texttt{e2/\allowbreak{}partA{*}.\allowbreak{}log}, \texttt{e2/\allowbreak{}partB{*}.\allowbreak{}log}, \texttt{e2/\allowbreak{}partB-\allowbreak{}f62c3b5.\allowbreak{}json} \\
\ref{tab:7}, \ref{tab:10} (rules) & \texttt{e4/\allowbreak{}seed\_\allowbreak{}rules.\allowbreak{}py}, \texttt{e4/\allowbreak{}survivors\_\allowbreak{}detail.\allowbreak{}py}, \texttt{e4/\allowbreak{}rules\_\allowbreak{}rerun\_\allowbreak{}killed.\allowbreak{}py} & \texttt{e4/\allowbreak{}plan-\allowbreak{}rules.\allowbreak{}json}, \texttt{e4/\allowbreak{}rules-\allowbreak{}w{*}.\allowbreak{}jsonl}, \texttt{e4/\allowbreak{}survivors-\allowbreak{}detail/\allowbreak{}} \\
\ref{tab:8}, \ref{tab:9}, \ref{tab:10} (formulas) & \texttt{e4/\allowbreak{}mutate\_\allowbreak{}rules.\allowbreak{}py}, \texttt{e4/\allowbreak{}formulas\_\allowbreak{}followup.\allowbreak{}py}, \texttt{e4/\allowbreak{}formulas\_\allowbreak{}differential.\allowbreak{}py}, \texttt{e4/\allowbreak{}settle\_\allowbreak{}undetermined.\allowbreak{}py}, \texttt{e4/\allowbreak{}formulas\_\allowbreak{}split.\allowbreak{}py} & \texttt{e4/\allowbreak{}plan-\allowbreak{}formulas.\allowbreak{}json}, \texttt{e4/\allowbreak{}formulas-\allowbreak{}followup-\allowbreak{}w{*}.\allowbreak{}jsonl}, \texttt{e4/\allowbreak{}formulas-\allowbreak{}differential/\allowbreak{}}, \texttt{e4/\allowbreak{}formulas-\allowbreak{}settle/\allowbreak{}} \\
\ref{tab:11} & \texttt{e5/\allowbreak{}seed\_\allowbreak{}rust.\allowbreak{}py} & \texttt{e5/\allowbreak{}plan.\allowbreak{}json}, \texttt{e5/\allowbreak{}results-\allowbreak{}r{*}.\allowbreak{}jsonl} \\
all & \texttt{analyze.\allowbreak{}py} & \texttt{summary.\allowbreak{}md} \\
\bottomrule
\end{tabularx}
\end{table*}

\section{Notes on the Evaluation}\label{app:B}

\emph{Reruns.} The first formula runs used several build workers at once, and a memory limit on the machine killed 34 Lean processes, each recorded as a rejection. We audited every result, reran every affected seed one build at a time, and report only the reruns. The first amount runs did not regenerate the calculator tests from the changed edition. The generator fills in the edition's basic claim amounts where a recorded case gives none, so those tests kept the correct amounts. We regenerated them for the 52 amount seeds that the PDOC results had not rejected and that the amounts generator accepts. The tests changed for seven seeds, all of which were then rejected, and the tables reflect these reruns.

\emph{Changes to the reference.} In the first replay, an edition with no recorded calculator results passed every check, and a hand-written record of a document passed the document comparison. We then merged a CI check that every edition has recorded calculator results; a complete list of the files an edition touches; a build that fails until a new edition has every per-edition proof; a check that the record of each document includes that document's checksum; and corrected counts in the documentation. Table~\ref{tab:6} is measured after these changes. One edit is not yet in the written procedure: a generator for the WebRAS tests has to be run, and CI flags it if it is forgotten.

\end{document}